 \documentclass[sigconf,nonacm]{acmart}
\usepackage{xcolor}

\AtBeginDocument{%
  }

\setcopyright{acmlicensed}
\copyrightyear{2027}
\acmYear{2027}
\acmDOI{XXXXXXX.XXXXXXX}
\acmConference[ISEC 2027]{20th Innovations in Software Engineering Conference}{February 2027}{India}
\acmISBN{978-1-4503-XXXX-X/2027/02}

\usepackage{booktabs}
\usepackage{graphicx}
\usepackage{booktabs}
\usepackage{tabularx}
\usepackage{placeins}
\usepackage{tcolorbox}
\usepackage{arydshln}
\usepackage{multirow}
\usepackage{enumitem}
\usepackage{array}
\usepackage{tikz}
\usetikzlibrary{shapes.geometric, arrows.meta, positioning}
\begin{document}

\title{Beyond Performance: Evaluating LLM Explanations and Errors in CrowdRE Requirement Classification}


\author{Uttam Kumar}
\affiliation{%
  \institution{Indian Institute of Technology Patna}
  \city{Patna}
  \country{India}
}
\email{uttam_24a12res1147@iitp.ac.in}

\author{Vimaleswar A}
\affiliation{%
  \institution{Indian Institute of Science Education and Research Bhopal}
  \city{Bhopal}
  \country{India}
}
\email{vimaleswar20@iiserb.ac.in}

\author{Arpit Sharma}
\affiliation{%
  \institution{Indian Institute of Science Education and Research Bhopal}
  \city{Bhopal}
  \country{India}
}
\email{arpit@iiserb.ac.in}

\begin{abstract}

Crowd-based Requirements Engineering (CrowdRE) leverages digital platforms to collect requirements from diverse stakeholders, but the resulting heterogeneous and unstructured data make manual classification labor-intensive and prone to errors. Although Large Language Models (LLMs) have shown promise in requirements classification, existing studies have primarily focused on classification performance, with limited attention to explanation quality and the reasoning failures underlying misclassifications. To address this gap, we systematically evaluate LLM-based CrowdRE sector classification by jointly examining classification performance, class separability, explanation quality, and reasoning failures. We evaluate four open-source LLMs using three prompting strategies across seven classification tasks, comprising Binary, Tertiary, and Quaternary tasks with high-F1 (HF1) and low-F1 (LF1) class combinations, and a Quinary task covering all five sectors. Classification performance is measured using Macro-F1, while generated explanations are evaluated using CTC, BERTScore, and ROUGE-L against verified reference explanations. The highest Macro-F1 of 92.64\% is achieved by Llama-3.3-70B with FSR on Binary HF1. Qwen2.5-72B achieves the highest CTC of 59.42\% and BERTScore of 74.64\% with FSR on Tertiary HF1, and the highest ROUGE-L of 46.93\% with EZS on the Binary HF1 task. Furthermore, explanation quality scores exhibit smaller reductions than classification performance as task granularity increases, indicating that the two capture distinct aspects of model behavior. Analysis of 879 misclassifications identifies Incorrect Logical Rule as the predominant error type, accounting for 68.37\% of errors, followed by Hallucination at 13.65\%, Decompositional Reasoning Failure at 10.69\%, and Surface Feature Reliance at 7.28\%. These findings highlight the importance of evaluating LLM-based requirements classification beyond label prediction by jointly considering explanation quality and underlying error patterns.

\end{abstract}

\ccsdesc[500]{Software and its engineering~Requirements analysis}
\ccsdesc[300]{Computing methodologies~Natural language processing}

\keywords{Natural Language Processing, Large Language Models, Requirements Engineering, CrowdRE, Prompt Engineering, Empirical Study.}

\maketitle

\section{Introduction}
\label{sec:intro}

Crowd-based Requirements Engineering (CrowdRE) represents an approach to Requirements Engineering (RE) in which requirements-related knowledge is elicited, processed, and managed from a large and diverse population of stakeholders, collectively referred to as ``the crowd'' \cite{crowd2017,crowd1}. Unlike traditional RE practices, which generally depend on a relatively small and predefined group of stakeholders \cite{Pohlbook}, CrowdRE exploits digital communication and feedback channels, including app stores, social media, online discussion forums, and customer support platforms. These channels provide access to a wider range of stakeholder perspectives, thereby enhancing the breadth and representativeness of requirements elicitation while also providing insights into the commercial feasibility of software products \cite{crowd2014}. However, the extensive use of such sources produces large quantities of heterogeneous and unstructured natural language (NL) data. Extracting meaningful requirements from this data through manual inspection is labor-intensive, time-consuming, and prone to inconsistencies and human error.

In recent years, Large Language Models (LLMs) \cite{minaee2025llmssurvey} have emerged as a promising approach for automating the classification of software requirements into semantically meaningful categories. Existing studies \cite{ChetanGAI,AlessioCorr25,ChaudharyJA25} indicate that LLMs can perform requirements categorization effectively, owing largely to their pre-training on large and diverse textual corpora. In particular, their ability to operate in zero-shot and few-shot settings enables classification with limited task-specific supervision, thereby reducing the need for large collections of manually labeled training data. This characteristic is especially relevant to CrowdRE, where developing large and reliable annotated datasets remains challenging due to the human effort required for data labeling and quality assurance \cite{AlessioIEEE,MurukannaiahAS17}.

Although LLMs have demonstrated promising performance across various RE and CrowdRE classification tasks, existing evaluations have primarily focused on classification performance by examining different models, architectures, prompting strategies, and configuration choices \cite{AlessioCorr25}. These evaluations typically rely on aggregate metrics such as accuracy, precision, recall, and F1-score, while offering limited insights into explanation quality and the types of errors reflected in model outputs. This limitation is particularly relevant to CrowdRE requirements, as requirements collected from crowdsourced sources can vary considerably in terminology, structure, specificity, and context, potentially resulting in diverse classification errors. Therefore, analyzing generated explanations alongside classification outcomes can provide a more comprehensive understanding of the failure patterns exhibited by LLMs beyond their overall classification performance.

To address this gap, this study presents a systematic evaluation of LLM-based classification performance, explanation quality, and explanation-driven error patterns in CrowdRE sector classification. A sector refers to a specialized service, knowledge, or technology domain in which software organizations or their constituent subunits operate \cite{10.1145/3412841.3442005,SHARMA2026112724}. Specifically, the study considers four classification granularities: binary, tertiary, quaternary, and quinary. The binary, tertiary, and quaternary settings are further divided into high-F1 (HF1) and low-F1 (LF1) class combinations, while the quinary setting considers all five sectors, resulting in seven classification tasks \cite{SHARMA2026112724}. Four open-source LLMs from the Tiny and Small categories \cite{10.1145/3748522.3779730} are evaluated: Gemma-3-12B, Gemma-3-27B, Llama-3.3-70B, and Qwen2.5-72B. This selection also considers the practical relevance of models with varying computational requirements. Each model is evaluated using three prompting strategies: Enhanced Zero-Shot (EZS), Few-Shot with Reasoning (FSR), and Fact Check List (FCL). Beyond classification performance, the quality of generated explanations is assessed using ROUGE-L, CTC, and BERTScore by comparing them against manually verified reference explanations. Furthermore, misclassified instances from selected model-prompt configurations are analyzed and categorized into four error types: Hallucination, Surface Feature Reliance, Incorrect Logical Rule, and Decompositional Reasoning Failure. Together, these analyzes provide a comprehensive evaluation of classification performance, explanation quality, and the failure patterns reflected in LLM-generated explanations.

More specifically, this empirical study is guided by the following research questions (RQs):

\begin{itemize} 

\item \textbf{RQ1:} How do model choice and prompting strategy affect classification performance across different CrowdRE sector classification tasks? 
\item \textbf{RQ2:} How do model choice and prompting strategy affect the quality of explanations generated for CrowdRE sector classification? 
\item \textbf{RQ3:} What reasoning failure patterns can be identified through explanation-driven analysis of misclassified CrowdRE requirements? 
\item \textbf{RQ4:} What lessons can be learned, and what are their implications for LLM-based CrowdRE? 

\end{itemize}


The contributions of this paper are as follows: 

\begin{enumerate}
    \item A systematic evaluation of four open-source LLMs across seven CrowdRE sector classification tasks using three prompting strategies.
    
    \item A comprehensive joint assessment of classification performance using Macro-F1 and generated explanation quality using CTC, BERTScore, and ROUGE-L.
    
    \item An explanation-driven analysis of 879 misclassified instances categorized into four error types.
    
    \item An empirical analysis of the relationship between classification performance and explanation quality across different task granularities and model-prompt configurations.
    
    \item A publicly available replication package\footnote{\url{https://github.com/VimaleswarA/CrowdRE}} to support further research on CrowdRE classification and explanation-based error analysis within the RE community.
\end{enumerate}

To the best of our knowledge, this is the first empirical study in RE to jointly investigate classification performance, explanation quality, and reasoning failures reflected in model-generated explanations. By focusing on open-source LLMs, this study promotes accessible and reproducible research in RE, enabling transparent comparisons without relying on proprietary systems.

\textit{Organization of the Paper.} Section \ref{sec:related} presents the related work. Section \ref{sec:methodology} describes the research methodology. Section \ref{sec:results} presents the empirical results. Section \ref{sec:discussion} discusses the findings and answers the research questions. Section \ref{sec:threats} examines the threats to validity. Finally, Section \ref{sec:conclusion} concludes the paper and outlines directions for future research.

\section{Related Work}
\label{sec:related}

In this section, we review recent studies that are closely aligned with the research problems addressed in this paper.


\subsection{LLM-based Requirements Classification}
\label{subsec:llm-requirements}

The emergence of LLMs has introduced new approaches to requirements classification that rely on prompting rather than conventional task-specific training or fine-tuning. A systematic literature review of LLM applications in RE identified requirements classification as an emerging application area and highlighted the opportunities and challenges associated with adopting LLMs in RE \cite{AlessioCorr25}. Similarly, a SWOT analysis examined the applicability of LLMs across different RE activities, including requirements elicitation and analysis \cite{ChetanGAI}. Collectively, these studies highlight the growing role of LLMs in requirements engineering.

Several studies have investigated zero-shot and related approaches for requirements classification. Ferrari et al. \cite{Ferrari23ZSL} proposed a zero-shot framework based on pre-trained embeddings of requirements and their corresponding class labels, eliminating the need for manually labeled training data and reporting stronger performance from general-purpose models than RE-specific models. Abdeen et al. \cite{Abdeen2025RE} investigated zero-shot multi-label requirements classification and found that increasing model size does not necessarily lead to improved classification performance. Other studies have applied LLMs and related language models to requirements and user-feedback classification, including app-review classification \cite{ChaudharyJA25} and feedback-driven requirements development \cite{MallyaFZD26}. These studies demonstrate the potential of LLM-based approaches for requirements-related classification while also highlighting challenges in handling implicit meaning, contextual information, and domain-specific interpretation. Rejithkumar et al. \cite{RejithkumarA25} introduced NICE, which combines non-functional requirement identification and classification with natural language explanation generation using small language models. However, these studies do not focus on the evaluation of explanation quality or the empirical characterization of LLM failure modes.   

Recently, in \cite{10.1145/3748522.3779730}, the authors evaluated open-source LLMs and prompting strategies for CrowdRE sector classification in quaternary and quinary settings, reporting Macro-F1 scores of up to 86.71\% and 74.00\%, respectively. Their findings demonstrated the potential of open-source LLMs for sector classification without task-specific training and provided a foundation for further investigation. Building on this work, the present study extends the evaluation to binary and tertiary classification while retaining quaternary and quinary settings. In addition, the present study investigates classification performance across class combinations of varying difficulty, evaluates the quality of generated explanations, and systematically analyzes reasoning failures reflected in misclassified requirements. Thus, this study provides a broader assessment of LLM-based CrowdRE classification by jointly considering classification outcomes, explanation quality, and error patterns.

In addition to requirements classification, LLMs have also been applied to various other RE and formal methods tasks, including the identification of deontic modalities in software contracts \cite{DBLP:conf/re/RejithkumarAG23}, ambiguity detection \cite{FantechiGPS23}, variability detection \cite{FantechiGS24}, requirements dependency detection \cite{Lionel26dep}, automation of elicitation interviews \cite{AtaeiCGWMT25}, translation of unstructured natural language into temporal logic specifications \cite{cosler2023nl2spec}, and translation of linear temporal logic specifications into natural language descriptions \cite{DBLP:conf/enase/AS26}. These studies further demonstrate the potential of LLMs across diverse RE activities.

\section{Methodology}
\label{sec:methodology}

This section describes the methodology adopted to evaluate open-source LLMs for CrowdRE sector classification, explanation quality, and error analysis.

\subsection{Dataset}
\label{sec:dataset}

We used the publicly available CrowdRE dataset \cite{DBLP:conf/re/MurukannaiahAS16}, which contains 2,966 real-world crowd-generated software requirements for the smart-home domain. The dataset has been used in several RE studies \cite{10.1145/3748522.3779730, 10.1145/3412841.3442005, 8491159, SHARMA2026112724, DBLP:conf/indiaSE/BhatiaM020}, including studies on sector classification. Each requirement is represented by six attributes: role, feature, benefit, application domain, tags, and date-time of creation. The requirements are labeled with five sectors/application domains: Energy, Entertainment, Health, Safety, and Other.

Following previous studies \cite{SHARMA2026112724, 10.1145/3748522.3779730}, we use the feature and benefit attributes as the textual representation of each requirement. These attributes are merged to form a single requirement statement that captures both the intended functionality and its associated benefit. For example, the feature ``Control over Temperature at any time'' and its benefit ``I can save money on my electricity bill'' are merged as `Control over Temperature at any time, I can save money on my electricity bill,'' which is labeled as ``Energy''. Similarly, the feature ``My smart home sends me a text when my kid gets home from school'' and its benefit ``I can feel comfortable knowing that they made it home safely that day'' are merged as ``My smart home sends me a text when my kid gets home from school, I can feel comfortable knowing that they made it home safely that day,'' which is labeled as ``Safety''. The resulting statements serve as inputs to the LLMs. The sector-wise distribution of the complete dataset is reported in Table \ref{tab:dataset-statistics}.

\begin{table}[t]
\centering
\caption{Sector-wise distribution of the CrowdRE dataset}
\label{tab:dataset-statistics}
\renewcommand{\arraystretch}{1.1}
\setlength{\tabcolsep}{9pt}
\begin{tabular}{lcc}
\toprule
\textbf{Sector} & \textbf{No. of Requirements} & \textbf{Percentage} \\
\midrule
Energy        & 626 & 21.1\% \\
Entertainment & 471 & 15.9\% \\
Health        & 593 & 20.0\% \\
Safety        & 892 & 30.1\% \\
Other         & 384 & 12.9\% \\
\bottomrule
\end{tabular}
\end{table}

\begin{table}
\centering
\caption{Classification task configurations and corresponding baseline Macro-F1 scores \cite{SHARMA2026112724}}
\label{tab:task-config}
\renewcommand{\arraystretch}{1.1}
\setlength{\tabcolsep}{4pt}
\small
\begin{tabular}{@{}p{2.3cm} p{4.4cm} c@{}}
\toprule
\textbf{Task} & \textbf{Classes} & \textbf{Macro-F1} \\
\midrule
Binary HF1 & Energy, Safety & 0.895 \\
Binary LF1 & Health, Other & 0.655 \\
Tertiary HF1 & Energy, Entertainment, Safety & 0.829 \\
Tertiary LF1 & Health, Energy, Other & 0.618 \\
Quaternary HF1 & Health, Energy, Entertainment, Safety & 0.750 \\
Quaternary LF1 & Health, Entertainment, Safety, Other & 0.613 \\
Quinary & All five sectors & 0.623 \\
\bottomrule
\end{tabular}
\end{table}

\subsection{Construction and Sampling of Classification Tasks}
\label{sec:task-sampling}

Building on prior studies \cite{SHARMA2026112724, 10.1145/3748522.3779730}, the experimental design considers binary, tertiary, quaternary, and quinary classification tasks to evaluate sector classification at different levels of granularity. For each  task, a balanced dataset of 300 requirements was constructed by hierarchically sampling an equal number of requirements from each selected sector: 150 per sector for binary, 100 for tertiary, 75 for quaternary, and 60 for quinary classification. Thus, the samples for each higher-level classification task were drawn from the corresponding samples of the preceding level while maintaining equal representation across classes. Sampling was performed using a fixed \texttt{random\_state=42}, and the same sampled requirements for each task were used across all models and prompting strategies to ensure a controlled comparison.

For the binary, tertiary, and quaternary tasks, two class combinations were selected based on the logistic-regression baseline reported in previous work \cite{SHARMA2026112724}: those with the highest and lowest Macro-F1 scores, denoted HF1 and LF1, respectively. HF1 represents a comparatively easier classification scenario, whereas LF1 represents a more challenging one. The quinary task includes all five sectors and therefore has a single class combination. The resulting seven classification tasks are summarized in Table \ref{tab:task-config}.

\begin{figure*}
\centering
\begin{tcolorbox}[
    width=\textwidth,
    colback=white,
    colframe=black,
    boxrule=0.5pt,
    arc=0pt,
    left=6pt,
    right=6pt,
    top=6pt,
    bottom=6pt
]
\small
You are an expert requirements analyst for smart home applications. Your task is to classify a software requirement into exactly one class label and provide a concise explanation for the assigned label.

\textbf{Class Labels:}
\begin{itemize}
    \item Energy: Monitoring, controlling, optimizing, managing energy consumption or energy-related resources.
    \item Entertainment: Media consumption, content delivery, audio/video systems, gaming, or user entertainment experiences.
    \item Health: Physical health, healthcare monitoring, medication management, fitness, or well-being.
    \item Safety: Protection of users, property, or assets from hazards, accidents, intrusions, emergencies, or security threats.
    \item Other: General home automation, convenience, communication, information management, device coordination, or other smart home functions.
\end{itemize}

\textbf{Available Labels for this classification:} \{available\_labels\}

\textbf{Rules:}
\begin{enumerate}
    \item Assign exactly one sector class label from the available labels.
    \item Use the category definitions to understand the meaning of each label.
    \item Base the classification and explanation only on information
    explicitly stated or strongly implied in the requirement.
    \item Do not hallucinate.
    \item Do not mention, compare, or reference any class label other
    than the assigned label.
    \item Focus on the requirement's primary objective, functionality,
    and user benefit.
    \item Generate a concise explanation in exactly only in two sentences.
\end{enumerate}

\textbf{You MUST respond in this exact format:}

\texttt{Label: <LABEL>}\\
\texttt{Explanation: This requirement is classified as <LABEL> because...}

\end{tcolorbox}
\caption{Adapted EZS prompt template used for sector classification and explanation generation}
\label{fig:ezs-prompt}
\end{figure*}

The baseline results further illustrate the relative classification difficulty of the selected class combinations. For binary classification, HF1 achieved a Macro-F1 score of 0.895, compared with 0.655 for LF1. A similar pattern was observed in the tertiary (0.829 vs. 0.618) and quaternary (0.750 vs. 0.613) tasks. These differences indicate that the HF1 combinations are comparatively easier to classify, whereas the LF1 combinations present greater challenges in distinguishing the selected classes. This distinction enables the evaluation of LLM performance under classification scenarios with varying levels of class difficulty.

\subsection{LLM Selection and Categorization}
\label{sec:model-selection}

Following the empirical taxonomy proposed in \cite{10.1145/3748522.3779730}, the LLMs were categorized into five groups: Tiny, Small, Medium, Large, and Ultra, based on parameter count (in billions) and quantized INT4 download size (in GB). The category assignments and model information were adopted from their study. Standard Transformer (ST) models are based on the Transformer architecture \cite{VaswaniSPUJGKP17} and can generate both classification outputs and NL explanations within a single response. This study focuses on models from the Tiny and Small categories because they offer a practical trade-off between computational requirements and classification capability, particularly for resource-constrained deployment settings. From each category, the two ST models with the highest average Macro-F1 scores across the five prompting strategies on the quinary classification task, as reported in \cite{10.1145/3748522.3779730}, were selected. Accordingly, Gemma-3-27B and Gemma-3-12B were selected from the Tiny category, while Llama-3.3-70B and Qwen2.5-72B were selected from the Small category. These four models were subsequently used throughout the classification and explanation experiments in this study.

\subsection{Prompt Selection}
\label{sec:prompt-selection}

The prompting strategies used in this study were selected based on the quinary classification results reported in \cite{10.1145/3748522.3779730}. FSR, EZS, and FCL were selected based on their high-performing prompt-model combinations observed in the quinary classification task. Enhanced Zero-Shot (EZS) provides task-specific guidance, including domain context, class definitions, constraints, and output-format requirements, without in-context examples. Few-Shot with Reasoning (FSR) incorporates worked examples, typically 2-5, demonstrating the expected classification and explanation patterns. Fact Check List (FCL) provides a structured set of criteria or verification steps to consider before generating the final response \cite{DBLP:journals/corr/abs-2302-11382}. The names and general definitions of these strategies were adopted from \cite{10.1145/3748522.3779730}, while their prompt templates were adapted to the objectives of the present study. Specifically, the adapted prompts instruct the LLMs to assign a sector label and provide a concise explanation for the assigned label. An example of the adapted EZS prompt is presented in Figure \ref{fig:ezs-prompt}.

For FSR prompting strategy, two examples were manually selected from the original CrowdRE dataset for each of the five sectors, resulting in a total of ten carefully selected in-context examples. These examples were excluded from the 300 requirements sampled for evaluation to avoid overlap between the few-shot examples and the evaluation data. The same set of ten examples was used across all models and classification tasks to ensure a consistent and controlled experimental comparisons.

\subsection{Reference Explanation Generation}
\label{sec:reference-explanations}

The CrowdRE dataset \cite{DBLP:conf/re/MurukannaiahAS16} provides sector labels but does not include explanations to support the assigned labels. Since this study evaluates both sector classification performance and the quality of explanations generated by LLMs, reference explanations are required for automatic explanation evaluation. Therefore, reference explanations were generated using ChatGPT\footnote{\url{https://chat.openai.com}} (GPT-5.5 model) from each merged feature-benefit requirement and its ground-truth sector label. Each generated explanation was manually verified by the first and second authors to assess their factual accuracy, relevance, and semantic suitability. Any identified errors were corrected to ensure that the explanations accurately represent the requirements and their corresponding sector labels. The resulting verified explanations were used as reference explanations for the automatic evaluation of those generated by the target LLMs.

\subsection{Experimental Setup and Execution}
\label{sec:experimental-setup}

All experiments were conducted under controlled conditions to ensure a fair, reproducible, and consistent comparison. Each model was evaluated on the same task-specific datasets using all three prompting strategies. The models were executed locally using quantized INT4 GGUF files through the \texttt{llama.cpp} inference pipeline on an NVIDIA RTX PRO 6000 Blackwell GPU. The decoding configuration was kept fixed with temperature $=0.0$, top-p $=1.0$, maximum generation length $=256$ tokens, and context size $=4096$ tokens. Following the recommendation of Renze \cite{renze-2024}, the temperature was set to $0.0$ to reduce variability arising from stochastic decoding.

\subsection{Evaluation Metrics}
\label{sec:metrics}

The evaluation was conducted from two perspectives: sector classification performance and explanation quality.

\subsubsection{Sector Classification}
\label{sec:classification-metrics}

Classification performance was evaluated using macro-averaged Precision, Recall, and F1-score. These metrics treat each sector equally by first computing the corresponding measure for each class and then averaging across all classes. For each class $c$, the F1-score and Macro-F1 are defined as follows:

\begin{equation}
\begin{aligned}
F1_c &= \frac{2P_cR_c}{P_c+R_c},
&
\text{Macro-F1} &= \frac{1}{C}\sum_{c=1}^{C}F1_c.
\end{aligned}
\end{equation}

where $P_c$ and $R_c$ denote the Precision and Recall for class $c$, respectively, and $C$ represents the total number of sectors (classes). Macro-F1 assigns equal weight to each sector by averaging class-wise F1-scores. For brevity, only Macro-F1 scores are reported in the classification results.

\subsubsection{Explanation Quality}
\label{sec:explanation-metrics}

Explanation quality was evaluated using automatic metrics by comparing the explanations generated by the LLMs against the verified reference explanations described in Section \ref{sec:reference-explanations}. Three metrics were used: CTC-based Content Preservation, BERTScore, and ROUGE-L. These metrics capture complementary aspects of the alignment between a generated explanation $y$ and its corresponding reference explanation $x$.

CTC measures content preservation through bidirectional information alignment. Following the preservation metric proposed by Deng et al. \cite{deng-etal-2021-compression} for transduction tasks, it evaluates information alignment in both directions: from the generated explanation to the reference and from the reference to the generated explanation. In this study, the metric assesses how well the generated explanations preserve the information conveyed by the references while maintaining bidirectional alignment between them. The CTC score is defined as follows:

\begin{equation}
\mathrm{CTC}(y,x)=
\frac{2\,\overline{A}(y\rightarrow x)\, 
\overline{A}(x\rightarrow y)}
{\overline{A}(y\rightarrow x)+\overline{A}(x\rightarrow y)}
\end{equation}

where $\overline{A}(y\rightarrow x)$ and $\overline{A}(x\rightarrow y)$ denote the mean token-level information alignment from the generated explanation to the reference explanation and vice versa, respectively. This bidirectional formulation captures the extent to which the generated explanation preserves information expressed in the reference while limiting the introduction of information not supported by the reference.

BERTScore \cite{DBLP:conf/iclr/ZhangKWWA20} measures semantic similarity using contextual token embeddings. ROUGE-L \cite{lin2004rouge} computes the longest common subsequence between the generated and reference explanations, capturing lexical overlap and word-order information. ROUGE-1 and ROUGE-2 were also calculated to measure unigram and bigram level lexical overlap, respectively, while METEOR \cite{banerjee2005meteor} accounts for partial matches through stemming and synonym alignment. However, ROUGE-1, ROUGE-2, and METEOR results are not reported due to space constraints. Higher scores indicate better alignment between the generated and reference explanations across the reported metrics. For ease of interpretation, all metric scores are reported on a percentage scale by multiplying the original scores by 100.

\subsection{Explanation-Driven Error Analysis}
\label{subsec:error-method}

To investigate the reasoning failures underlying model misclassifications, we analyze the generated explanations associated with these predictions. The analysis first distinguishes classification outcomes based on the ground-truth label and the allowed candidate label set. Subsequently, the explanations associated with erroneous predictions are examined to identify and categorize the reasoning failures reflected in the generated explanations.

\subsubsection{Classification Outcome Categories}

Each prediction is assigned to one of three outcome categories based on its relationship to the ground-truth label and the allowed candidate label set. A \textbf{Correct Classification} occurs when the predicted label matches the ground-truth label. An \textbf{Incorrect Classification} occurs when the predicted label belongs to the allowed candidate label set but does not match the ground-truth label. An \textbf{Invalid Classification} occurs when the predicted label does not belong to the allowed candidate label set. For example, in the Tertiary HF1 task, the allowed candidate labels are Energy, Entertainment, and Safety. If the ground-truth label is Energy, a prediction of Energy is considered a Correct Classification, whereas predictions of Entertainment or Safety are considered Incorrect Classifications. Predictions of Health or Other, which are outside the candidate label set, are considered Invalid Classifications. In this study, misclassifications collectively refer to both Incorrect and Invalid Classifications.

\subsubsection{Error Types}

For Incorrect Classification instances, the generated explanation was examined by the first author to identify the primary reasoning failure evident in the explanation underlying each incorrect prediction. The identified error types were subsequently reviewed by the second author, and any disagreements were discussed and resolved through further consultation with the third author. Inspired by existing error-taxonomy studies \cite{DBLP:journals/corr/abs-2601-15812}, the observed reasoning failures were systematically organized into four major error types specific to this study.

\begin{itemize}
    \item \textbf{Hallucination (E1):} The model introduces assumptions, scenarios, purposes, or relationships that are unsupported by the requirements and uses these fabricated associations to justify the classification.

    \item \textbf{Surface Feature Reliance (E2):} The model relies on individual words, phrases, or surface-level lexical cues rather than interpreting the overall intent of the requirement, thereby overlooking more informative contextual information.

    \item \textbf{Incorrect Logical Rule (E3):} The model identifies the relevant functionality or intent of the requirement but applies an incorrect or overly simplified rule when mapping the identified intent to a class, resulting in an incorrect prediction.

    \item \textbf{Decompositional Reasoning Failure (E4):} The model decomposes the requirement into multiple conceptual components but incorrectly interprets or prioritizes one component over another, resulting in an incorrect classification.
\end{itemize}

Each Incorrect Classification instance was assigned to the error type corresponding to the primary reasoning failure evident in its generated explanation. Invalid Classification instances were handled separately because their predicted labels do not belong to the allowed candidate label set. For the purpose of error analysis, all Invalid Classification instances were assigned to Hallucination (E1), as the model produces a label outside the defined classification space rather than selecting one of the available candidate labels. The error distributions are presented and analyzed in Section \ref{subsec:error-analysis-results}.

\section{Results}
\label{sec:results}
This section presents the results of our empirical study.

\subsection{Classification Performance}

Classification performance is evaluated using Macro-F1. Table \ref{tab:classification-results} reports results across the Binary, Tertiary, Quaternary, and Quinary tasks for the Tiny and Small model categories. HF1 and LF1 are reported separately for the first three tasks, while Quinary uses a single Macro-F1 across all five sectors.

For the Binary task, Small model configurations outperform Tiny model configurations in both HF1 and LF1. For HF1, FSR achieves the highest score in both categories, with Llama-3.3-70B using FSR attaining the overall highest score of 92.64\%, while Gemma-3-27B with FSR achieves the highest Tiny model score of 90.84\%. For LF1, EZS performs best, with Llama-3.3-70B using EZS attains the overall highest score of 74.93\%, while Gemma-3-27B using EZS achieves the highest Tiny model score of 67.62\%. Thus, the best Small model configuration exceeds the best Tiny model configuration by 1.80 percentage points for HF1 and 7.31 percentage points for LF1.

For the Tertiary task, Small model configurations outperform Tiny model configurations for both HF1 and LF1, although the best performing prompting strategy differs across categories. For HF1, Llama-3.3-70B using FSR attains the overall highest score of 91.69\%, while Gemma-3-27B using EZS achieves the highest Tiny model score of 91.52\%. For LF1, Llama-3.3-70B using EZS attains the overall highest score of 72.31\%, whereas Gemma-3-27B using FCL achieves the highest Tiny model score of 68.99\%. Thus, the best Small model configuration exceeds the best Tiny model configuration by 0.17 and 3.32 percentage points for HF1 and LF1, respectively.



\begin{table}
\centering
\caption{Macro-F1 Score (in \%) across Binary, Tertiary, Quaternary, and Quinary tasks}
\label{tab:classification-results}
\small
\setlength{\tabcolsep}{2.5pt}
\renewcommand{\arraystretch}{1.15}

\resizebox{\columnwidth}{!}{%
\begin{tabular}{
@{}
>{\centering\arraybackslash}m{2.0cm}
>{\centering\arraybackslash}m{0.65cm}
@{\hspace{15pt}}
cc
cc
cc
c
@{}
}
\toprule

\multirow{2}{*}{\textbf{Model}} &
\multirow{2}{*}{\textbf{Prompt}} &
\multicolumn{2}{c}{\textbf{Binary}} &
\multicolumn{2}{c}{\textbf{Tertiary}} &
\multicolumn{2}{c}{\textbf{Quaternary}} &
\multirow{2}{*}{\textbf{Quinary}} \\

\cmidrule(l{0.5pt}r{0.5pt}){3-4}
\cmidrule(l{0.5pt}r{0.5pt}){5-6}
\cmidrule(l{0.5pt}r{0.5pt}){7-8}

& & \textbf{HF1} & \textbf{LF1}
& \textbf{HF1} & \textbf{LF1}
& \textbf{HF1} & \textbf{LF1} \\

\midrule

\multicolumn{9}{l}{\textit{Tiny Models}} \\[2pt]

Gemma-3-12B
& EZS & 84.01 & 65.87 & 85.91 & 65.33 & 80.09 & 69.06 & 69.66 \\
& FCL & 81.88 & 64.68 & 86.16 & 65.81 & 81.20 & 70.44 & 69.62 \\
& FSR & 90.08 & 66.98 & 87.87 & 66.93 & 81.20 & 71.47 & 70.01 \\

\noalign{\vskip 1pt}
\hdashline
\noalign{\vskip 1pt}

Gemma-3-27B
& EZS & 90.20 & 67.62 & 91.52 & 67.46 & 85.53 & 70.95 & 72.34 \\
& FCL & 89.21 & 67.52 & 90.35 & 68.99 & \textbf{85.82} & 71.42 & \textbf{73.68} \\
& FSR & 90.84 & 66.64 & 91.14 & 68.61 & 81.10 & 71.24 & 71.66 \\

\midrule

\multicolumn{9}{l}{\textit{Small Models}} \\[2pt]

Llama-3.3-70B
& EZS & 90.26 & \textbf{74.93} & 91.64 & \textbf{72.31} & 81.82 & 72.00 & 72.45 \\
& FCL & 91.96 & 73.60 & 91.63 & 70.88 & 82.30 & 71.51 & 71.17 \\
& FSR & \textbf{92.64} & 71.40 & \textbf{91.69} & 70.81 & 84.59 & 71.54 & 72.72 \\

\noalign{\vskip 1pt}
\hdashline
\noalign{\vskip 1pt}

Qwen2.5-72B
& EZS & 90.19 & 73.04 & 90.53 & 70.75 & 83.29 & 71.70 & 71.32 \\
& FCL & 89.59 & 72.64 & 90.52 & 70.30 & 82.49 & 70.18 & 71.68 \\
& FSR & 92.60 & 70.90 & 90.01 & 69.97 & 81.57 & \textbf{72.92} & 72.88 \\

\bottomrule
\end{tabular}%
}
\end{table}

The results are more mixed for the Quaternary task across class combinations and prompting strategies. For HF1, Gemma-3-27B using FCL achieves the highest overall score of 85.82\%, while Llama-3.3-70B using FSR achieves the highest Small model score of 84.59\%. Thus, the best performing Tiny model configuration exceeds the best performing Small model configuration by 1.23 percentage points for HF1. In contrast, for LF1, Qwen2.5-72B using FSR achieves the overall highest score of 72.92\%, compared with 71.47\% for the best Tiny configuration, Gemma-3-12B using FSR. Therefore, the best performing Small model configuration exceeds the best performing Tiny model configuration by 1.45 percentage points for LF1. These results indicate that the relative performance varies across Quaternary class combinations and prompting strategies.

For the Quinary task, Tiny model configurations again outperform Small model configurations. Gemma-3-27B using FCL achieves the highest score of 73.68\%, while Qwen2.5-72B using FSR achieves the highest Small model score of 72.88\%, resulting in a 0.80 percentage point gap. Thus, among the seven task comparisons, the best-performing Small model configurations achieve higher Macro-F1 scores in five cases, while the best-performing Tiny model configurations achieve higher scores in the remaining two. Moreover, LF1 scores are consistently lower than HF1 scores across tasks, indicating that LF1 class combinations are more challenging across both model categories and prompting strategies.

Across the seven classification tasks, the best-performing prompting strategy varies depending on the model and task. FSR achieves the highest Macro-F1 scores for Binary HF1, Tertiary HF1, and Quaternary LF1. EZS achieves the highest scores for Binary LF1 and Tertiary LF1, while FCL performs best for Quaternary HF1 and Quinary. Notably, FCL achieves the highest scores in both of these tasks with the Tiny model category. These results indicate that no single prompting strategy consistently outperforms the others across all classification tasks, highlighting the dependence of prompting effectiveness on both model and classification task.



\begin{table*}[t]
\centering
\caption{Explanation quality scores (in \%) across Binary HF1, Binary LF1, Tertiary HF1, and Tertiary LF1 classification tasks}
\label{tab:explanation-quality-hf1-lf1}
\footnotesize
\setlength{\tabcolsep}{3.5pt}
\renewcommand{\arraystretch}{1.15}

\resizebox{\textwidth}{!}{%
\begin{tabular}{
@{}
>{\centering\arraybackslash}m{2.1cm}
>{\centering\arraybackslash}m{0.65cm}
@{\hspace{15pt}}
ccc
@{\hspace{3pt}}
ccc
@{\hspace{3pt}}
ccc
@{\hspace{3pt}}
ccc
@{}
}
\toprule

\multirow{2}{*}{\textbf{Model}} &
\multirow{2}{*}{\textbf{Prompt}} &
\multicolumn{3}{c}{\textbf{Binary HF1}} &
\multicolumn{3}{c}{\textbf{Binary LF1}} &
\multicolumn{3}{c}{\textbf{Tertiary HF1}} &
\multicolumn{3}{c}{\textbf{Tertiary LF1}} \\

\cmidrule(l{0.5pt}r{0.5pt}){3-5}
\cmidrule(l{0.5pt}r{0.5pt}){6-8}
\cmidrule(l{0.5pt}r{0.5pt}){9-11}
\cmidrule(l{0.5pt}r{0.5pt}){12-14}

& &
\textbf{ROUGE-L} & \textbf{CTC} & \textbf{BERTScore} &
\textbf{ROUGE-L} & \textbf{CTC} & \textbf{BERTScore} &
\textbf{ROUGE-L} & \textbf{CTC} & \textbf{BERTScore} &
\textbf{ROUGE-L} & \textbf{CTC} & \textbf{BERTScore} \\

\midrule

\multicolumn{14}{l}{\textit{Tiny Models}} \\[2pt]

Gemma-3-12B
& EZS
& 41.59 & 54.37 & 72.17
& 39.85 & 48.99 & 69.53
& 43.00 & 55.48 & 73.07
& 40.49 & 48.95 & 69.66 \\

& FCL
& 42.79 & 54.34 & 72.19
& 38.86 & 47.34 & 68.82
& 43.69 & 54.42 & 72.62
& 40.12 & 48.12 & 69.18 \\

& FSR
& 44.40 & 58.00 & 73.79
& 40.59 & 50.53 & 69.89
& 42.96 & 56.40 & 73.16
& 41.93 & 52.57 & 70.92 \\

\noalign{\vskip 1pt}
\hdashline
\noalign{\vskip 1pt}

Gemma-3-27B
& EZS
& 38.78 & 51.17 & 70.51
& 35.57 & 46.48 & 68.85
& 38.84 & 51.33 & 71.04
& 36.64 & 47.08 & 69.19 \\

& FCL
& 39.13 & 51.80 & 70.91
& 36.03 & 46.82 & 68.94
& 39.07 & 51.49 & 71.27
& 36.93 & 47.26 & 69.07 \\

& FSR
& 41.83 & 56.21 & 72.93
& 40.53 & 50.96 & 70.35
& 41.87 & 55.83 & 72.96
& 41.40 & 52.47 & 71.17 \\

\midrule

\multicolumn{14}{l}{\textit{Small Models}} \\[2pt]

Llama-3.3-70B
& EZS
& 39.83 & 53.36 & 71.68
& 36.95 & 46.85 & 69.27
& 39.66 & 53.00 & 72.01
& 37.96 & 48.13 & 69.69 \\

& FCL
& 39.44 & 52.42 & 71.59
& 36.33 & 45.85 & 69.19
& 38.60 & 51.21 & 71.58
& 37.01 & 46.70 & 69.40 \\

& FSR
& 41.54 & 56.59 & 72.99
& 38.86 & 50.54 & 69.99
& 40.80 & 55.65 & 72.95
& 39.62 & 51.99 & 70.75 \\

\noalign{\vskip 1pt}
\hdashline
\noalign{\vskip 1pt}

Qwen2.5-72B
& EZS
& \textbf{46.93} & 58.57 & 73.67
& \textbf{44.20} & \textbf{53.69} & 70.89
& \textbf{46.33} & 58.51 & 74.00
& \textbf{45.35} & 54.93 & 71.64 \\

& FCL
& 44.96 & 57.80 & 73.39
& 42.79 & 53.43 & 71.04
& 44.13 & 56.95 & 73.35
& 43.45 & 53.62 & 71.21 \\

& FSR
& 45.73 & \textbf{59.23} & \textbf{74.43}
& 42.00 & 53.50 & \textbf{71.26}
& 45.44 & \textbf{59.42} & \textbf{74.64}
& 43.96 & \textbf{55.16} & \textbf{72.27} \\

\bottomrule
\end{tabular}%
}
\end{table*}










\subsection{Explanation Quality}
\label{subsec:explanation-quality}

Explanation quality is assessed using three metrics: ROUGE-L, CTC, and BERTScore. These metrics capture complementary aspects of alignment between the generated and reference explanations, including lexical overlap, content similarity, and semantic similarity. Higher values indicate greater alignment with the reference explanation. The results across all evaluated model-prompt configurations are presented in Tables \ref{tab:explanation-quality-hf1-lf1} and \ref{tab:explanation-quality-quaternary-quinary}.

Across the evaluated tasks, ROUGE-L ranges from 35.57\% to 46.93\%, CTC from 45.85\% to 59.42\%, and BERTScore from 68.82\% to 74.64\%. Qwen2.5-72B records the highest individual value for each metric, with the highest CTC and BERTScore obtained on Tertiary HF1 using FSR at 59.42\% and 74.64\%, respectively, and the highest ROUGE-L obtained on Binary HF1 using EZS at 46.93\%.

\subsubsection{Model-level Comparison.}

Within the Tiny category, Gemma-3-12B generally achieves higher ROUGE-L, CTC, and BERTScore values than Gemma-3-27B across the evaluated task settings. For instance, under FSR on Binary HF1, Gemma-3-12B achieves ROUGE-L, CTC, and BERTScore values of 44.40\%, 58.00\%, and 73.79\%, respectively, compared with 41.83\%, 56.21\%, and 72.93\% for Gemma-3-27B under the same task and prompt. A similar pattern is observed for Tertiary HF1 with FSR, where Gemma-3-12B achieves  42.96\%, 56.40\%, and 73.16\%, compared with 41.87\%, 55.83\%, and 72.96\% for Gemma-3-27B. For Quaternary HF1 with FSR, Gemma-3-12B achieves 43.07\%, 55.88\%, and 72.81\%, compared with 41.52\%, 54.75\%, and 72.37\% for Gemma-3-27B. For Quinary with FSR, Gemma-3-12B also achieves 41.73\%, 53.45\%, and 71.56\%, compared with 40.95\%, 52.62\%, and 71.32\% for Gemma-3-27B. This contrasts with the classification results, where Gemma-3-27B generally achieves higher Macro-F1 scores than Gemma-3-12B, indicating that the larger Tiny model does not consistently produce better-aligned explanations. 

Among the Small models, Qwen2.5-72B consistently achieves higher ROUGE-L, CTC, and BERTScore values than Llama-3.3-70B across all evaluated task settings. For example, under FSR on Binary HF1, Qwen2.5-72B achieves ROUGE-L, CTC, and BERTScore values of 45.73\%, 59.23\%, and 74.43\%, respectively, compared with 41.54\%, 56.59\%, and 72.99\% for Llama-3.3-70B. This difference is also evident on Tertiary HF1 with FSR, where Qwen2.5-72B achieves 45.44\%, 59.42\%, and 74.64\%, compared with 40.80\%, 55.65\%, and 72.95\% for Llama-3.3-70B. A similar pattern is observed for the Quinary task, where Qwen2.5-72B with FSR achieves ROUGE-L, CTC, and BERTScore values of 44.17\%, 56.97\%, and 73.23\%, respectively, compared with 40.02\%, 53.33\%, and 71.55\% for Llama-3.3-70B. Overall, Qwen2.5-72B records the highest individual values for all three explanation quality metrics, demonstrating that explanation quality varies between models within the same category.

\begin{table*}[t]
\centering
\caption{Explanation quality scores (in \%) across Quaternary HF1, Quaternary LF1, and Quinary classification tasks}
\label{tab:explanation-quality-quaternary-quinary}
\tiny
\setlength{\tabcolsep}{0.8pt}
\renewcommand{\arraystretch}{0.82}

\resizebox{\textwidth}{!}{%
\begin{tabular}{
@{}
>{\centering\arraybackslash}m{1.8cm}
>{\centering\arraybackslash}m{0.55cm}
@{\hspace{8pt}}
ccc
@{\hspace{4pt}}
ccc
@{\hspace{4pt}}
ccc
@{}
}
\toprule

\multirow{2}{*}{\textbf{Model}} &
\multirow{2}{*}{\textbf{Prompt}} &
\multicolumn{3}{c}{\textbf{Quaternary HF1}} &
\multicolumn{3}{c}{\textbf{Quaternary LF1}} &
\multicolumn{3}{c}{\textbf{Quinary}} \\

\cmidrule(l{0.4pt}r{0.4pt}){3-5}
\cmidrule(l{0.4pt}r{0.4pt}){6-8}
\cmidrule(l{0.4pt}r{0.4pt}){9-11}

& &
\textbf{ROUGE-L} & \textbf{CTC} & \textbf{BERTScore} &
\textbf{ROUGE-L} & \textbf{CTC} & \textbf{BERTScore} &
\textbf{ROUGE-L} & \textbf{CTC} & \textbf{BERTScore} \\

\midrule

\multicolumn{11}{l}{\textit{Tiny Models}} \\[1pt]

Gemma-3-12B
& EZS
& 42.78 & 54.51 & 72.56
& 41.05 & 52.27 & 71.25
& 41.36 & 51.95 & 71.21 \\

& FCL
& 43.04 & 53.30 & 72.08
& 41.82 & 52.37 & 71.33
& 41.94 & 51.80 & 71.11 \\

& FSR
& 43.07 & 55.88 & 72.81
& 41.44 & 52.79 & 71.26
& 41.73 & 53.45 & 71.56 \\

\noalign{\vskip 2pt}
\hdashline
\noalign{\vskip 2pt}

Gemma-3-27B
& EZS
& 38.33 & 50.79 & 70.90
& 37.35 & 49.27 & 70.19
& 37.75 & 49.38 & 70.24 \\

& FCL
& 38.86 & 51.07 & 71.04
& 37.80 & 49.28 & 70.12
& 38.36 & 49.79 & 70.25 \\

& FSR
& 41.52 & 54.75 & 72.37
& 40.37 & 52.14 & 70.90
& 40.95 & 52.62 & 71.32 \\

\midrule

\multicolumn{11}{l}{\textit{Small Models}} \\[1pt]

Llama-3.3-70B
& EZS
& 39.66 & 52.67 & 71.86
& 38.11 & 50.65 & 70.79
& 38.74 & 50.93 & 70.97 \\

& FCL
& 39.02 & 51.54 & 71.59
& 37.52 & 49.06 & 70.52
& 37.95 & 49.63 & 70.63 \\

& FSR
& 40.28 & 54.69 & 72.40
& 39.42 & 53.26 & 71.69
& 40.02 & 53.33 & 71.55 \\

\noalign{\vskip 2pt}
\hdashline
\noalign{\vskip 2pt}

Qwen2.5-72B
& EZS
& \textbf{46.25} & 57.87 & 73.75
& \textbf{44.59} & 56.28 & 72.63
& \textbf{45.38} & 56.78 & 72.79 \\

& FCL
& 44.00 & 56.50 & 73.03
& 42.51 & 54.44 & 71.84
& 43.30 & 55.08 & 72.07 \\

& FSR
& 44.46 & \textbf{58.07} & \textbf{74.04}
& 43.03 & \textbf{56.29} & \textbf{72.84}
& 44.17 & \textbf{56.97} & \textbf{73.23} \\

\bottomrule
\end{tabular}%
}
\end{table*}

\subsubsection{Prompt-level Comparison.}

The prompting strategies exhibit different patterns across the three explanation quality metrics. FSR achieves the highest CTC in six of the seven task settings, with the exception of Binary LF1, where EZS records a CTC of 53.69\%. FSR achieves the highest BERTScore in all seven tasks, whereas EZS consistently produces the highest ROUGE-L scores. 

For Binary HF1, Qwen2.5-72B with FSR achieves the highest CTC and BERTScore across the 12 model-prompt configurations, with scores 59.23\% and 74.43\%, respectively, whereas Qwen2.5-72B with EZS achieves the highest ROUGE-L score of 46.93\%. For Binary LF1, Qwen2.5-72B with EZS achieves the highest CTC and ROUGE-L, with scores of 53.69\% and 44.20\%, respectively, while FSR achieves the highest BERTScore of 71.26\%. For the Tertiary task, Qwen2.5-72B with FSR achieves the highest CTC and BERTScore values across all 12 combinations for both HF1 and LF1, reaching 59.42\% and 74.64\% for HF1 and 55.16\% and 72.27\% for LF1, respectively. In contrast, EZS achieves the highest ROUGE-L scores, reaching 46.33\% for HF1 and 45.35\% for LF1. 

For the Quaternary task, Qwen2.5-72B with FSR achieves the highest CTC and BERTScore for both HF1 and LF1. The corresponding CTC scores are 58.07\% and 56.29\%, while the BERTScore values are 74.04\% and 72.84\%, respectively. EZS produces the highest ROUGE-L scores of 46.25\% for HF1 and 44.59\% for LF1. For the Quinary task, Qwen2.5-72B with FSR achieves the highest CTC and BERTScore values across all 12 model-prompt combinations, with scores of 56.97\% and 73.23\%, respectively, whereas EZS achieves the highest ROUGE-L value at 45.38\%. Overall, Qwen2.5-72B records the highest individual scores across all three explanation quality metrics. These results indicate that FSR provides stronger content and semantic alignment, as reflected by CTC and BERTScore, whereas EZS achieves greater lexical overlap, as measured by ROUGE-L.

\subsubsection{Comparison of Explanation Quality across Class Combinations.}

The explanation quality results reveal a consistent difference between HF1 and LF1 across the Binary, Tertiary, and Quaternary tasks, with LF1 configurations generally achieving lower ROUGE-L, CTC, and BERTScore values than their corresponding HF1 configurations. For instance, Qwen2.5-72B using FSR, the ROUGE-L, CTC, and BERTScore scores decrease from 45.73\%, 59.23\%, and 74.43\% for Binary HF1 to 42.00\%, 53.50\%, and 71.26\% for Binary LF1, respectively. A similar pattern is observed in Tertiary classification, where the corresponding scores decrease from 45.44\%, 59.42\%, and 74.64\% to 43.96\%, 55.16\%, and 72.27\%. For Quaternary classification, the scores decrease from 44.46\%, 58.07\%, and 74.04\% to 43.03\%, 56.29\%, and 72.84\%, respectively. These results suggest that the more challenging LF1 class combinations are generally associated with lower alignment between generated and reference explanations, which is consistent with their lower classification performance.

However, the reductions in explanation quality are generally smaller than the corresponding reductions in classification Macro-F1. For Qwen2.5-72B with FSR, the Binary HF1 to LF1 classification scores decrease by 3.73, 5.73, and 3.17 percentage points for ROUGE-L, CTC, and BERTScore, respectively, compared with a 21.70 percentage point decrease in Macro-F1. For Tertiary classification, the corresponding explanation quality metrics decrease by 1.48, 4.26, and 2.37 percentage points compared with a 20.04 percentage point decrease in Macro-F1. Similarly, for Quaternary classification, the decreases are 1.43, 1.78, and 1.20 percentage points, respectively, compared with an 8.65 percentage point decrease in Macro-F1. Thus, these results show that although LF1 configurations are associated with lower explanation quality, the magnitude of this decrease is generally smaller than that observed for classification performance, suggesting that classification performance and explanation quality capture distinct aspects of LLM-based requirements classification.

\subsubsection{Classification and Explanation Quality.}

The results show that the model-prompt configuration achieving the highest classification performance does not necessarily yield the highest explanation quality. For Binary HF1, Llama-3.3-70B with FSR achieves the highest Macro-F1 score of 92.64\%, whereas Qwen2.5-72B with FSR achieves the highest CTC and BERTScore of 59.23\% and 74.43\%, respectively, while EZS yields the highest ROUGE-L of 46.93\%. A similar pattern is observed for Tertiary HF1, where Llama-3.3-70B with FSR achieves the highest Macro-F1 score of 91.69\%, while Qwen2.5-72B with FSR achieves the highest CTC and BERTScore at 59.42\% and 74.64\%, respectively, and EZS achieves the highest ROUGE-L of 46.33\%. For Quaternary HF1, Gemma-3-27B with FCL achieves the highest Macro-F1 of 85.82\%, whereas Qwen2.5-72B achieves the highest CTC and BERTScore at 58.07\% and 74.04\%, respectively, with FSR, and achieves the highest ROUGE-L of 46.25\% with EZS. Similarly, for the Quinary task, Gemma-3-27B with FCL achieves the highest Macro-F1 of 73.68\%, while Qwen2.5-72B with FSR achieves the highest CTC and BERTScore of 56.97\% and 73.23\%, respectively. Qwen2.5-72B with EZS also achieves the highest ROUGE-L score of 45.38\%. These findings highlight the distinction between classification performance and explanation quality.

\subsubsection{Effect of Classification Granularity on Explanation Quality.}

Classification performance and explanation quality do not necessarily change to the same extent as classification tasks become more fine-grained. To illustrate this, we consider three model-prompt configurations across the Binary HF1 and Quinary tasks. For Qwen2.5-72B with FSR, ROUGE-L, CTC, and BERTScore decrease from 45.73\%, 59.23\%, and 74.43\% in Binary HF1 to 44.17\%, 56.97\%, and 73.23\% in Quinary, corresponding to reductions of 1.56, 2.26, and 1.20 percentage points, respectively. In contrast, Macro-F1 decreases from 92.60\% to 72.88\%, a reduction of 19.72 percentage points. A similar pattern is observed for Llama-3.3-70B with FSR, where the three explanation metrics decrease from 41.54\%, 56.59\%, and 72.99\% in Binary HF1 to 40.02\%, 53.33\%, and 71.55\% in Quinary, representing reductions of 1.52, 3.26, and 1.44 percentage points, respectively. Its Macro-F1 decreases from 92.64\% to 72.72\%, a reduction of 19.92 percentage points. 
For Llama-3.3-70B with EZS, ROUGE-L, CTC, and BERTScore decrease by 1.09, 2.43, and 0.71 percentage points, respectively, while Macro-F1 drops by 17.81 percentage points from 90.26\% to 72.45\%. These examples indicate that, across the selected configurations, explanation quality is notably less affected by increasing classification granularity than classification performance. This further highlights that the two measures capture distinct aspects of LLM-based requirements classification.

\subsection{Explanation-Driven Error Analysis}
\label{subsec:error-analysis-results}

To investigate reasoning failures, we analyzed 879 misclassifications from 14 model-prompt configurations. For each of the seven classification settings, we selected the configuration achieving the highest Macro-F1 score within each of the Tiny and Small categories, based on the results reported in Table \ref{tab:classification-results}. This resulted in 469 errors from Tiny models and 410 from Small models, comprising both Incorrect and Invalid Classifications. Incorrect Classification instances were categorized using the E1-E4 error taxonomy, while Invalid Classification instances were assigned to E1, as described in Section \ref{subsec:error-method}. Tables \ref{tab:error-tiny} and \ref{tab:error-small} present the respective error distributions. E3 is the predominant error type in both categories, accounting for 65.67\% of Tiny and 71.46\% of Small model errors, followed by E1 at 17.06\% and 9.76\%, E4 at 10.23\% and 11.22\%, and E2 at 7.04\% and 7.56\%, respectively. Overall, E3 accounts for 601 of the 879 errors, representing 68.37\% of all misclassifications.

The distribution of error types also varies across classification settings and model categories. E3 dominates all LF1 configurations for both Tiny and Small models, reaching 86.81\% and 87.50\% in Binary LF1, respectively. In contrast, E1 is the dominant error type across the three HF1 settings for Tiny models, accounting for 41.38\%, 56.25\%, and 58.18\% of errors in Binary, Tertiary, and Quaternary HF1, respectively. For Small models, E3 remains dominant across all three HF1 settings, accounting for 40.91\%, 44.00\%, and 47.83\% of errors, respectively. E4 accounts for a smaller but non-negligible proportion of errors, while E2 is the least frequent error type overall, accounting for 7.28\% of the analyzed errors.

\begin{table}
\centering
\caption{Error type distribution for the Tiny model category}
\label{tab:error-tiny}
\resizebox{\columnwidth}{!}{%
\begin{tabular}{@{}llrrrrr@{}}
\toprule
\textbf{Task} & \textbf{Model-Prompt} & \textbf{Total} & \textbf{E1} & \textbf{E2} & \textbf{E3} & \textbf{E4} \\
\midrule
Binary HF1 & Gemma-3-27B-FSR & 29 & 41.38\% & 6.90\% & 34.48\% & 17.24\% \\
Binary LF1 & Gemma-3-27B-EZS & 91 & 5.49\% & 6.59\% & 86.81\% & 1.10\% \\
Tertiary HF1 & Gemma-3-27B-EZS & 32 & 56.25\% & 6.25\% & 28.13\% & 9.38\% \\
Tertiary LF1 & Gemma-3-27B-FCL & 96 & 10.42\% & 3.13\% & 78.13\% & 8.33\% \\
Quaternary HF1 & Gemma-3-27B-FCL & 55 & 58.18\% & 10.91\% & 23.64\% & 7.27\% \\
Quaternary LF1 & Gemma-3-12B-FSR & 84 & 3.57\% & 8.33\% & 69.05\% & 19.05\% \\
Quinary & Gemma-3-27B-FCL & 82 & 0.00\% & 8.54\% & 78.05\% & 13.41\% \\
\midrule
\textbf{Overall} & & \textbf{469} & \textbf{17.06\%} & \textbf{7.04\%} & \textbf{65.67\%} & \textbf{10.23\%} \\
\bottomrule
\end{tabular}%
}
\end{table}

\begin{table}
\centering
\caption{Error type distribution for the Small model category}
\label{tab:error-small}
\resizebox{\columnwidth}{!}{%
\begin{tabular}{@{}llrrrrr@{}}
\toprule
\textbf{Task} & \textbf{Model-Prompt} & \textbf{Total} & \textbf{E1} & \textbf{E2} & \textbf{E3} & \textbf{E4} \\
\midrule
Binary HF1 & Llama-3.3-70B-FSR & 22 & 31.82\% & 9.09\% & 40.91\% & 18.18\% \\
Binary LF1 & Llama-3.3-70B-EZS & 72 & 5.56\% & 5.56\% & 87.50\% & 1.39\% \\
Tertiary HF1 & Llama-3.3-70B-FSR & 25 & 36.00\% & 4.00\% & 44.00\% & 16.00\% \\
Tertiary LF1 & Llama-3.3-70B-EZS & 84 & 9.52\% & 4.76\% & 75.00\% & 10.71\% \\
Quaternary HF1 & Llama-3.3-70B-FSR & 46 & 26.09\% & 10.87\% & 47.83\% & 15.22\% \\
Quaternary LF1 & Qwen2.5-72B-FSR & 79 & 0.00\% & 8.86\% & 77.22\% & 13.92\% \\
Quinary & Qwen2.5-72B-FSR & 82 & 0.00\% & 9.76\% & 78.05\% & 12.20\% \\
\midrule
\textbf{Overall} & & \textbf{410} & \textbf{9.76\%} & \textbf{7.56\%} & \textbf{71.46\%} & \textbf{11.22\%} \\
\bottomrule
\end{tabular}%
}
\end{table}

\subsubsection{Dominant Reasoning Failure: Incorrect Logical Rule.}

The most prominent reasoning failure is E3, which accounts for 601 of the 879 analyzed errors, corresponding to 68.37\% of all errors. This indicates that in many misclassifications, the generated explanation identifies relevant information from the requirement but applies an incorrect rule when assigning it to a sector. In such cases, the explanation may capture aspects of the requirement that are relevant to the classification task, but the final sector assignment does not follow the appropriate mapping between the requirement's intent and the sector definitions. The prevalence of E3 across both model categories and multiple classification settings indicates that incorrect sector mapping is a recurring source of classification errors.

\subsubsection{Hallucination in HF1 Settings for Tiny Models.}

E1 is the second most frequent error type, accounting for 120 of the 879 analyzed errors, corresponding to 13.65\% of all errors. Its distribution varies across classification settings and model categories. In HF1 settings, E1 is the dominant error type across Binary HF1, Tertiary HF1, and Quaternary HF1 for the Tiny models, accounting for 41.38\%, 56.25\%, and 58.18\% of errors, respectively. For Small models, however, E3 remains dominant across all three HF1 configurations, while E1 accounts for 31.82\%, 36.00\%, and 26.09\%, respectively. In contrast, E3 is dominant across all LF1 configurations for both model categories. Thus, E1 is particularly prominent in the HF1 settings for Tiny models, whereas E3 dominates the LF1 settings and remains the predominant error type for Small models across both HF1 and LF1. This pattern highlights differences in the distribution of reasoning failures across classification settings and model categories.

\subsubsection{Least Frequent Error Type: Surface Feature Reliance}

E2 is the least frequent error type, accounting for 64 of the 879 analyzed errors, corresponding to 7.28\% of all errors. Its overall proportion is similar across the Tiny and Small model categories, accounting for 7.04\% and 7.56\% of errors, respectively. Across the individual configurations, E2 remains relatively infrequent, with its highest proportion observed in the Tiny Quaternary HF1 configuration at 10.91\%. These findings indicate that Surface Feature Reliance occurs less frequently than the other identified error types; however, it remains present across both model categories.

\subsubsection{Decompositional Reasoning Failure across Classification Settings.}

E4 accounts for 94 of the 879 analyzed errors, corresponding to 10.69\% of all errors. For Tiny models, E4 accounts for 5.00\%, 8.59\%, 14.39\%, and 13.41\% across Binary, Tertiary, Quaternary, and Quinary settings, respectively. Similarly, for Small models, E4 accounts for 5.32\%, 11.93\%, 14.40\%, and 12.20\%, respectively. Thus, E4 generally increases from Binary to Quaternary for both model categories, followed by a decrease in the Quinary setting. The highest individual E4 proportion occurs in the Tiny Quaternary LF1 configuration at 19.05\%, followed by the Small Binary HF1 configuration at 18.18\%.

\subsubsection{Effect of Model Category on Error Types.}

Error distributions differ between Tiny and Small models, particularly in HF1 settings. Overall, E1 accounts for 17.06\% of Tiny model errors and 9.76\% of Small model errors, whereas E3 accounts for 65.67\% and 71.46\%, respectively. Across the three HF1 settings, E1 is the predominant error category for Tiny models, accounting for 41.38\%, 56.25\%, and 58.18\% in Binary, Tertiary, and Quaternary classification, respectively. In contrast, E3 dominates Small models, representing 40.91\%, 44.00\%, and 47.83\%, respectively. For LF1 settings, E3 consistently dominates both categories, accounting for 86.81\%, 78.13\%, and 69.05\% for Tiny models and 87.50\%, 75.00\%, and 77.22\% for Small models across tasks. These findings highlight differences in the distribution of reasoning failures between model categories, particularly in HF1 settings, while demonstrating the consistent dominance of E3 in LF1 settings.

\subsubsection{Invalid Predictions and Output Compliance.}

Invalid Classification instances, where the predicted label does not belong to the allowed candidate label set, were examined separately to assess output compliance. As described in Section \ref{subsec:error-method}, these instances are categorized within E1 but distinguished from hallucination-related errors. Among the analyzed configurations, Gemma-3-27B produces no invalid predictions across the evaluated tasks, whereas Gemma-3-12B records a maximum invalid prediction rate of 1.3\% among its misclassifications. Llama-3.3-70B reaches a maximum of 6.7\%, whereas Qwen2.5-72B reaches 12.7\%. Thus, E1 encompasses both hallucination-related errors and Invalid Classification instances, with invalid predictions constituting a relatively small proportion of the analyzed misclassifications.

\subsubsection{Insights from Generated Explanations.}

Error analysis demonstrates that examining generated explanations alongside predicted labels provides a more detailed understanding of model failure patterns than classification outcomes alone. The predominance of E3 shows that incorrect mapping between the identified requirement intent and the assigned sector is a major source of misclassification, while E1 and E4 capture additional failure patterns involving unsupported information and the interpretation of multiple conceptual components, respectively. E2 further highlights instances in which models rely on surface-level lexical cues rather than on the overall context of the requirements. These findings demonstrate how analyzing generated explanations can help characterize the reasoning failures underlying incorrect classifications.

\section{Discussion}
\label{sec:discussion}

This section discusses the key findings of the study in relation to the research questions and highlights their implications.

\subsection{RQ1: Effects of Model and Prompting on Classification Performance}

The results indicate that model choice and prompting strategy jointly influence classification performance across different task granularities and class combinations. Small model configurations achieve higher Macro-F1 scores in five of the seven task comparisons, while Tiny configurations perform better in Quaternary HF1 and Quinary classification. The observed Macro-F1 scores range from 64.68\% for Gemma-3-12B with FCL on Binary LF1 to 92.64\% for Llama-3.3-70B with FSR on Binary HF1. Regarding prompting strategies, FSR achieves the highest scores in Binary HF1, Tertiary HF1, and Quaternary LF1, whereas EZS performs best in Binary LF1 and Tertiary LF1. FCL achieves the highest scores in Quaternary HF1 and Quinary classification, particularly with Gemma-3-27B from the Tiny category. Furthermore, LF1 configurations consistently achieve lower Macro-F1 scores than their corresponding HF1 configurations across Binary, Tertiary, and Quaternary tasks, indicating greater classification difficulty for these class combinations. Overall, the findings suggest that classification performance depends on the interaction between model choice, prompting strategy, and the underlying task difficulty.

\subsection{RQ2: Effects of Model and Prompting on Explanation Quality}

The results indicate that both model choice and prompting strategy influence explanation quality, although their effects differ across the evaluation metrics and do not necessarily correspond to classification performance. Within the Tiny category, Gemma-3-12B generally achieves higher explanation quality scores than Gemma-3-27B, whereas Qwen2.5-72B consistently outperforms Llama-3.3-70B within the Small category and records the highest individual scores across all three metrics. Regarding prompting strategies, FSR provides stronger content and semantic alignment, achieving the highest CTC in six of the seven task settings and the highest BERTScore in all seven, while EZS consistently achieves the highest ROUGE-L scores, indicating greater lexical overlap. Furthermore, LF1 configurations generally exhibit lower explanation quality than their corresponding HF1 configurations, although the reductions are considerably smaller than those observed in classification performance. A similar difference between classification performance and explanation quality is observed when comparing Binary HF1 with the Quinary task. For three selected model-prompt configurations, namely Qwen2.5-72B with FSR and Llama-3.3-70B with FSR and EZS, the reductions in ROUGE-L, CTC, and BERTScore range from 0.71 to 3.26 percentage points, whereas the corresponding Macro-F1 reductions range from 17.81 to 19.92 percentage points. These findings suggest that increasing classification granularity affects classification performance more substantially than explanation quality in the selected configurations. Overall, the results demonstrate that model choice and prompting strategy influence different dimensions of explanation quality, while classification performance and explanation quality capture distinct aspects of LLM-based requirements classification.

\subsection{RQ3: Reasoning Failure Patterns in Misclassified Requirements}

The error analysis reveals that the E3 is the predominant error type, accounting for 68.37\% of the analyzed misclassifications. E3 is particularly prevalent across LF1 settings, where it consistently dominates for both Tiny and Small models, indicating that these errors frequently involve incorrect mapping between the identified requirement intent and the corresponding sector. In contrast, E1 is more prominent in HF1 settings for Tiny models, while E3 remains dominant for Small models, highlighting differences in error distributions across categories. E4 represents for a smaller but non-negligible proportion of errors, whereas E2 is the least frequent error type. Invalid Classification also contribute to E1, although their occurrence varies across models. Overall, these findings demonstrate that explanation-driven error analysis provides insights into specific failure patterns underlying misclassifications that are not captured by aggregate evaluation metrics alone. While Macro-F1 measures classification performance and CTC, BERTScore, and ROUGE-L assess alignment with reference explanations, error analysis offers a more detailed characterization of the reasoning failure patterns reflected in model generated outputs.

\subsection{RQ4: Lessons Learned and Implications}
\label{subsec:lessons-implications}

\noindent\textit{1. Evaluate models on representative classification tasks before deployment:}
RE practitioners should evaluate candidate LLMs using requirements that are representative of their application domain and target classification tasks before selecting a model. Model size alone should not determine model selection, as suitability may vary depending on the task.

\noindent\textit{2. Prompting strategies should be aligned with the objective:} 
FSR generally achieves higher CTC and BERTScore values, whereas EZS achieves higher ROUGE-L values. However, the prompting strategy that achieves the highest classification performance varies across tasks and class combinations. RE practitioners should therefore select prompting strategies based on the desired outcome and evaluate multiple strategies to identify the most suitable approach for their classification task.

\noindent\textit{3. Classification performance and explanation quality should be evaluated separately:} 
The configuration achieving the highest classification performance does not necessarily generate the highest explanation quality. Therefore, RE practitioners should evaluate both predicted labels and their corresponding explanations when developing LLM-based RE systems.

\noindent\textit{4. Use explanations to diagnose classification errors:}
E3 is the predominant error type, accounting for 68.37\% of the analyzed errors. Model-generated explanations can provide insights into why an LLM assigns an incorrect sector to a requirement. Thus, RE practitioners can analyse these explanations to identify recurring classification errors and guide improvements in prompting strategies and classification approaches.

\section{Threats to Validity}
\label{sec:threats}

This section discusses the potential threats to the validity of our study.

\begin{itemize}[leftmargin=*]
    \item \textbf{External Validity:} Our study is based on the CrowdRE dataset, which contains requirements from the smart-home domain and covers five application sectors. Furthermore, the evaluation uses 300 balanced requirements per task, which may not fully reflect the natural class distribution and diversity of requirements in the original dataset. Therefore, the observed classification performance and explanation quality may not generalize to requirements from other domains or datasets. In addition, the evaluation considers four selected open-source LLMs from the Tiny and Small categories, and the results may differ for other models, model families, or model sizes. The error taxonomy reflects the failure patterns observed in this study and may require adaptation when applied to other requirements datasets or domains.
    \item \textbf{Internal Validity:} The study evaluates three prompting strategies and four selected LLMs using INT4 quantized models with a fixed inference configuration. Differences in model implementation, quantization methods, or prompt design may therefore influence the observed results. Furthermore, the error analysis considers only the best-performing model-prompt configuration within each category for each classification setting, which may influence the observed error distributions. Although the error annotations were reviewed by multiple authors and disagreements were resolved through discussion, some subjectivity may remain in assigning individual errors to the defined categories.
    \item \textbf{Construct Validity:} Macro-F1 depends on the quality of the ground-truth labels, and errors or ambiguities in the CrowdRE annotations may affect the reported results. Explanation quality is evaluated using ROUGE-L, CTC, and BERTScore, which capture lexical overlap, content preservation, and semantic similarity between generated and reference explanations, respectively, rather than directly assessing their factual or logical correctness. Consequently, higher metric values indicate greater alignment with the reference explanations but do not necessarily imply factual or logical correctness. Furthermore, the reference explanations were generated using GPT-5.5 and manually reviewed by the first and second authors. Although the manual review helps ensure their suitability, some interpretation or wording bias may remain, potentially influencing the evaluation scores.
    \item \textbf{Conclusion Validity:} The experiments use decoding with a temperature of $0.0$ and a single generation per requirement. Although this ensures consistent outputs under the same inference conditions, alternative decoding settings and repeated generations are not evaluated. Therefore, small differences between model-prompt configurations should be interpreted with caution.
\end{itemize}

\section{Conclusion and Future Work}
\label{sec:conclusion}

This study evaluated four open-source LLMs, namely Gemma-3-12B, Gemma-3-27B, Llama-3.3-70B, and Qwen2.5-72B, for CrowdRE sector classification and explanation generation across Binary, Tertiary, Quaternary, and Quinary classification tasks. The evaluation considered HF1 and LF1 class combinations for the first three tasks and three prompting strategies, namely EZS, FCL, and FSR. The results demonstrate that classification performance and explanation quality do not necessarily follow the same trends. Llama-3.3-70B with FSR achieves the highest Macro-F1 score of 92.64\% on Binary HF1, whereas Qwen2.5-72B records the highest scores across all three explanation quality metrics. Furthermore, explanation quality exhibits smaller reductions than classification performance as the classification tasks become increasingly fine-grained. The explanation-driven error analysis of 879 misclassifications further shows that Incorrect Logical Rule (E3) is the predominant error type, accounting for 68.37\% of the analyzed errors, followed by Hallucination (E1) at 13.65\%, Decompositional Reasoning Failure (E4) at 10.69\%, and Surface Feature Reliance (E2) at 7.28\%. Overall, these findings highlight the importance of independently evaluating classification performance and explanation quality, while examining generated explanations provides additional insights into the reasoning failures underlying misclassifications.

Future work can extend this study by evaluating additional LLMs, model sizes, domains, and prompting and decoding strategies to investigate the generalizability of our findings. The proposed E1-E4 taxonomy can be further refined and validated through larger-scale multi-expert annotation, supported by inter-annotator agreement analysis. Furthermore, techniques such as automatic prompt refinement and model fine-tuning can be explored to mitigate errors and improve LLM-based requirements classification.

\clearpage

\FloatBarrier
\nocite{*}
\bibliographystyle{ACM-Reference-Format}
\bibliography{references}

@inproceedings{10.1145/3412841.3442005,
  author       = {Kushagra Bhatia and
                  Arpit Sharma},
  title        = {Sector classification for crowd-based software requirements},
  booktitle    = {{SAC} '21: The 36th {ACM/SIGAPP} Symposium on Applied Computing, Virtual
                  Event, Republic of Korea, March 22-26, 2021},
  pages        = {1312--1320},
  publisher    = {{ACM}},
  year         = {2021},
  url          = {https://doi.org/10.1145/3412841.3442005},
  doi          = {10.1145/3412841.3442005},
  bibsource    = {dblp computer science bibliography, https://dblp.org}
}

@inproceedings{10.1145/3748522.3779730,
  author       = {Dhyey Shekhaliya and
                  Arpit Sharma},
  title        = {An Empirical Analysis of Large Language Models for Sector Classification
                  of Crowd-Based Software Requirements},
  booktitle    = {Proceedings of the 41st {ACM/SIGAPP} Symposium on Applied Computing,
                  {SAC} 2026, Grand Hotel Palace, Thessaloniki, Greece, March 23-27,
                  2026},
  pages        = {1418--1426},
  publisher    = {{ACM}},
  year         = {2026},
  url          = {https://doi.org/10.1145/3748522.3779730},
  doi          = {10.1145/3748522.3779730},
  bibsource    = {dblp computer science bibliography, https://dblp.org}
}

@article{SHARMA2026112724,
  author       = {Naimish Sharma and
                  Arpit Sharma},
  title        = {On the use of unsupervised machine learning for classification of
                  crowd-based software requirements},
  journal      = {J. Syst. Softw.},
  volume       = {234},
  pages        = {112724},
  year         = {2026},
  url          = {https://doi.org/10.1016/j.jss.2025.112724},
  doi          = {10.1016/J.JSS.2025.112724},
  bibsource    = {dblp computer science bibliography, https://dblp.org}
}

@inproceedings{DBLP:conf/re/MurukannaiahAS16,
  author       = {Pradeep K. Murukannaiah and
                  Nirav Ajmeri and
                  Munindar P. Singh},
  title        = {Acquiring Creative Requirements from the Crowd: Understanding the
                  Influences of Personality and Creative Potential in Crowd {RE}},
  booktitle    = {24th {IEEE} International Requirements Engineering Conference, {RE}
                  2016, Beijing, China, September 12-16, 2016},
  pages        = {176--185},
  publisher    = {{IEEE} Computer Society},
  year         = {2016},
  url          = {https://doi.org/10.1109/RE.2016.68},
  doi          = {10.1109/RE.2016.68},
  bibsource    = {dblp computer science bibliography, https://dblp.org}
}

@inproceedings{DBLP:conf/indiaSE/BhatiaM020,
  author       = {Kushagra Bhatia and
                  Siba Mishra and
                  Arpit Sharma},
  title        = {Clustering Glossary Terms Extracted from Large-Sized Software Requirements
                  using FastText},
  booktitle    = {{ISEC} 2020: 13th Innovations in Software Engineering Conference,
                  Jabalpur, India, February 27-29, 2020},
  pages        = {5:1--5:11},
  publisher    = {{ACM}},
  year         = {2020},
  url          = {https://doi.org/10.1145/3385032.3385039},
  doi          = {10.1145/3385032.3385039},
  bibsource    = {dblp computer science bibliography, https://dblp.org}
}

@INPROCEEDINGS{8491159,
  author={Gemkow, Tim and Conzelmann, Miro and Hartig, Kerstin and Vogelsang, Andreas},
  booktitle={2018 IEEE 26th International Requirements Engineering Conference (RE)}, 
  title={Automatic Glossary Term Extraction from Large-Scale Requirements Specifications}, 
  year={2018},
  volume={},
  number={},
  pages={412-417},
  doi={10.1109/RE.2018.00052}
}

@inproceedings{renze-2024,
    title = "The Effect of Sampling Temperature on Problem Solving in Large Language Models",
    author = "Renze, Matthew",
    booktitle = "Findings of the Association for Computational Linguistics: EMNLP 2024",
    month = nov,
    year = "2024",
    address = "Miami, Florida, USA",
    publisher = "Association for Computational Linguistics",
    doi = "10.18653/v1/2024.findings-emnlp.432",
    pages = "7346--7356"
}

@inproceedings{lin2004rouge,
  title={Rouge: A package for automatic evaluation of summaries},
  author={Lin, Chin-Yew},
  booktitle={Text summarization branches out},
  pages={74--81},
  year={2004}
}

@inproceedings{banerjee2005meteor,
    title = "{METEOR}: An Automatic Metric for {MT} Evaluation with Improved Correlation with Human Judgments",
    author = "Banerjee, Satanjeev  and
      Lavie, Alon",
    booktitle = "Proceedings of the {ACL} Workshop on Intrinsic and Extrinsic Evaluation Measures for Machine Translation and/or Summarization",
    month = jun,
    year = "2005",
    url = "https://aclanthology.org/W05-0909/",
    pages = "65--72"
}

@inproceedings{deng-etal-2021-compression,
    title = "Compression, Transduction, and Creation: A Unified Framework for Evaluating Natural Language Generation",
    author = "Deng, Mingkai  and
      Tan, Bowen  and
      Liu, Zhengzhong  and
      Xing, Eric  and
      Hu, Zhiting",
    booktitle = "Proceedings of the 2021 Conference on Empirical Methods in Natural Language Processing",
    month = nov,
    year = "2021",
    address = "Online and Punta Cana, Dominican Republic",
    publisher = "Association for Computational Linguistics",
    url = "https://aclanthology.org/2021.emnlp-main.599/",
    doi = "10.18653/v1/2021.emnlp-main.599",
    pages = "7580--7605",
}

@article{DBLP:journals/corr/abs-2601-15812,
  author       = {Shir Ashury{-}Tahan and
                  Yifan Mai and
                  Elron Bandel and
                  Michal Shmueli{-}Scheuer and
                  Leshem Choshen},
  title        = {ErrorMap and ErrorAtlas: Charting the Failure Landscape of Large Language
                  Models},
  journal      = {CoRR},
  volume       = {abs/2601.15812},
  year         = {2026},
  url          = {https://doi.org/10.48550/arXiv.2601.15812},
  doi          = {10.48550/ARXIV.2601.15812},
  bibsource    = {dblp computer science bibliography, https://dblp.org}
}

@book{Pohlbook,
  author    = {Klaus Pohl},
  title     = {Requirements Engineering - Fundamentals, Principles, and Techniques},
  publisher = {Springer},
  edition = {First},
  year      = {2010}
}

@inproceedings{crowd2014,
  author    = {Travis D. Breaux and
               Florian Schaub},
  title     = {Scaling requirements extraction to the crowd: Experiments with privacy
               policies},
  booktitle = {{IEEE} 22nd International Requirements Engineering Conference, {RE}
               2014, Karlskrona, Sweden, August 25-29, 2014},
  pages     = {163--172},
  publisher = {{IEEE} Computer Society},
  year      = {2014},
}

@article{crowd2017,
  author       = {Eduard C. Groen and
                  Norbert Seyff and
                  Raian Ali and
                  Fabiano Dalpiaz and
                  J{\"{o}}rg D{\"{o}}rr and
                  Emitza Guzman and
                  Mahmood Hosseini and
                  Jordi Marco and
                  Marc Oriol and
                  Anna Perini and
                  Melanie J. C. Stade},
  title        = {The Crowd in Requirements Engineering: The Landscape and Challenges},
  journal      = {{IEEE} Softw.},
  volume       = {34},
  number       = {2},
  pages        = {44--52},
  year         = {2017}
}

@inproceedings{MurukannaiahAS17,
  author       = {Pradeep K. Murukannaiah and
                  Nirav Ajmeri and
                  Munindar P. Singh},
  title        = {Toward Automating Crowd {RE}},
  booktitle    = {{RE}},
  pages        = {512--515},
  publisher    = {{IEEE} Computer Society},
  year         = {2017}
}

@ARTICLE{AlessioIEEE,
  author={Dalpiaz, Fabiano and Ferrari, Alessio and Franch, Xavier and Palomares, Cristina},
  journal={IEEE Software}, 
  title={Natural Language Processing for Requirements Engineering: The Best Is Yet to Come}, 
  year={2018},
  volume={35},
  number={5},
  pages={115-119}
}

@article{ChetanGAI,
  author       = {Chetan Arora and
                  John Grundy and
                  Mohamed Abdelrazek},
  title        = {Advancing Requirements Engineering through Generative {AI:} Assessing
                  the Role of LLMs},
  journal      = {CoRR},
  volume       = {abs/2310.13976},
  year         = {2023},
  url          = {https://doi.org/10.48550/arXiv.2310.13976},
  doi          = {10.48550/ARXIV.2310.13976},
  bibsource    = {dblp computer science bibliography, https://dblp.org}
}

@article{Ferrari23ZSL,
  author       = {Waad Alhoshan and
                  Alessio Ferrari and
                  Liping Zhao},
  title        = {Zero-shot learning for requirements classification: An exploratory
                  study},
  journal      = {Inf. Softw. Technol.},
  volume       = {159},
  pages        = {107202},
  year         = {2023}
}

@article{AlessioCorr25,
  author       = {Mohammad Amin Zadenoori and
                  Jacek Dabrowski and
                  Waad Alhoshan and
                  Liping Zhao and
                  Alessio Ferrari},
  title        = {Large Language Models (LLMs) for Requirements Engineering {(RE):}
                  {A} Systematic Literature Review},
  journal      = {CoRR},
  volume       = {abs/2509.11446},
  year         = {2025},
  url          = {https://doi.org/10.48550/arXiv.2509.11446},
  doi          = {10.48550/ARXIV.2509.11446},
}

@INPROCEEDINGS{Abdeen2025RE,
  author={Abdeen, Waleed and Unterkalmsteiner, Michael and Wnuk, Krzysztof and Ferrari, Alessio and Chatzipetrou, Panagiota},
  booktitle={2025 IEEE International Conference on Software Analysis, Evolution and Reengineering (SANER)}, 
  title={Language Models to Support Multi-Label Classification of Industrial Data}, 
  year={2025},
  volume={},
  number={},
  pages={45-55},
  doi={10.1109/SANER64311.2025.00013}
}

@inproceedings{MallyaFZD26,
  author       = {Manjeshwar Aniruddh Mallya and
                  Alessio Ferrari and
                  Mohammad Amin Zadenoori and
                  Jacek Dabrowski},
  title        = {From Online User Feedback to Requirements: Evaluating Large Language
                  Models for Classification and Specification Tasks},
  booktitle    = {Requirements Engineering: Foundation for Software Quality - 32nd International
                  Working Conference, {REFSQ} 2026, Pozna{\'{n}}, Poland, March
                  23-26, 2026, Proceedings},
  series       = {Lecture Notes in Computer Science},
  pages        = {161--177},
  publisher    = {Springer},
  year         = {2026},
  url          = {https://doi.org/10.1007/978-3-032-21423-2\_11},
  doi          = {10.1007/978-3-032-21423-2\_11}
}

@inproceedings{RejithkumarA25,
  author       = {Gokul Rejithkumar and
                  Preethu Rose Anish},
  title        = {{NICE:} Non-Functional Requirements Identification, Classification,
                  and Explanation Using Small Language Models},
  booktitle    = {47th {IEEE/ACM} International Conference on Software Engineering:
                  Software Engineering in Practice, SEIP@ICSE 2025, Ottawa, ON, Canada,
                  April 27 - May 3, 2025},
  pages        = {284--295},
  publisher    = {{IEEE}},
  year         = {2025},
  url          = {https://doi.org/10.1109/ICSE-SEIP66354.2025.00031},
  doi          = {10.1109/ICSE-SEIP66354.2025.00031}
}

@inproceedings{ChaudharyJA25,
  author       = {Mohit Chaudhary and
                  Chirag Jain and
                  Preethu Rose Anish},
  title        = {Exploring Zero-Shot App Review Classification with ChatGPT: Challenges
                  and Potential},
  booktitle    = {Proceedings of the 29th International Conference on Evaluation and
                  Assessment in Software Engineering, {EASE} 2025, Istanbul, Turkey,
                  June 17-20, 2025},
  pages        = {672--677},
  publisher    = {{ACM}},
  year         = {2025},
  url          = {https://doi.org/10.1145/3756681.3757036},
  doi          = {10.1145/3756681.3757036}
}

@article{minaee2025llmssurvey,
  author       = {Shervin Minaee and
                  Tom{\'{a}}s Mikolov and
                  Narjes Nikzad and
                  Meysam Chenaghlu and
                  Richard Socher and
                  Xavier Amatriain and
                  Jianfeng Gao},
  title        = {Large Language Models: {A} Survey},
  journal      = {CoRR},
  volume       = {abs/2402.06196},
  year         = {2024},
  url          = {https://doi.org/10.48550/arXiv.2402.06196},
  doi          = {10.48550/ARXIV.2402.06196},
  bibsource    = {dblp computer science bibliography, https://dblp.org}
}

@inproceedings{VaswaniSPUJGKP17,
 author = {Vaswani, Ashish and Shazeer, Noam and Parmar, Niki and Uszkoreit, Jakob and Jones, Llion and Gomez, Aidan N and Kaiser, \L ukasz and Polosukhin, Illia},
 booktitle = {NeurIPS},
 pages = {6000–6010},
 publisher = {Curran Associates, Inc.},
 title = {Attention is All you Need},
 volume = {30},
 year = {2017}
}

@article{DBLP:journals/corr/abs-2302-11382,
  author       = {Jules White and
                  Quchen Fu and
                  Sam Hays and
                  Michael Sandborn and
                  Carlos Olea and
                  Henry Gilbert and
                  Ashraf Elnashar and
                  Jesse Spencer{-}Smith and
                  Douglas C. Schmidt},
  title        = {A Prompt Pattern Catalog to Enhance Prompt Engineering with ChatGPT},
  journal      = {CoRR},
  volume       = {abs/2302.11382},
  year         = {2023},
  url          = {https://doi.org/10.48550/arXiv.2302.11382},
  doi          = {10.48550/ARXIV.2302.11382},
  bibsource    = {dblp computer science bibliography, https://dblp.org}
}

@inproceedings{DBLP:conf/re/RejithkumarAG23,
  author       = {Gokul Rejithkumar and
                  Preethu Rose Anish and
                  Smita Ghaisas},
  editor       = {Kurt Schneider and
                  Fabiano Dalpiaz and
                  Jennifer Horkoff},
  title        = {Automated Identification of Deontic Modalities in Software Engineering
                  Contracts: {A} Domain Adaptation-Based Generative Approach},
  booktitle    = {31st {IEEE} International Requirements Engineering Conference, {RE}
                  2023 - Workshops, Hannover, Germany, September 4-5, 2023},
  pages        = {72--75},
  publisher    = {{IEEE}},
  year         = {2023},
  url          = {https://doi.org/10.1109/REW57809.2023.00020},
  doi          = {10.1109/REW57809.2023.00020},
  bibsource    = {dblp computer science bibliography, https://dblp.org}
}

@inproceedings{FantechiGPS23,
  author       = {Alessandro Fantechi and
                  Stefania Gnesi and
                  Lucia C. Passaro and
                  Laura Semini},
  editor       = {Kurt Schneider and
                  Fabiano Dalpiaz and
                  Jennifer Horkoff},
  title        = {Inconsistency Detection in Natural Language Requirements using ChatGPT:
                  a Preliminary Evaluation},
  booktitle    = {31st {IEEE} International Requirements Engineering Conference, {RE}
                  2023, Hannover, Germany, September 4-8, 2023},
  pages        = {335--340},
  publisher    = {{IEEE}},
  year         = {2023},
  doi          = {10.1109/RE57278.2023.00045},
  bibsource    = {dblp computer science bibliography, https://dblp.org}
}

@article{Lionel26dep,
  author       = {Ikram Darif and
                  Feifei Niu and
                  Manel Abdellatif and
                  Lionel C. Briand and
                  S. Ramesh and
                  Arun Adiththan},
  title        = {Automating the Detection of Requirement Dependencies Using Large Language
                  Models},
  journal      = {CoRR},
  volume       = {abs/2602.22456},
  year         = {2026},
  eprinttype   = {arXiv},
  eprint       = {2602.22456},
  bibsource    = {dblp computer science bibliography, https://dblp.org}
}

@misc{DBLP:conf/iclr/ZhangKWWA20,
      title={BERTScore: Evaluating Text Generation with BERT}, 
      author={Tianyi Zhang and Varsha Kishore and Felix Wu and Kilian Q. Weinberger and Yoav Artzi},
      year={2020},
      eprint={1904.09675},
      archivePrefix={arXiv},
      url={https://arxiv.org/abs/1904.09675}, 
}

@inproceedings{FantechiGS24,
  author       = {Alessandro Fantechi and
                  Stefania Gnesi and
                  Laura Semini},
  title        = {Exploring LLMs' Ability to Detect Variability in Requirements},
  booktitle    = {Requirements Engineering: Foundation for Software Quality - 30th International Working Conference, {REFSQ} 2024, Winterthur, Switzerland, April 8-11,
                  2024, Proceedings},
  series       = {LNCS},
  volume       = {14588},
  pages        = {178--188},
  publisher    = {Springer},
  year         = {2024},
  url          = {https://doi.org/10.1007/978-3-031-57327-9\_11},
  bibsource    = {dblp computer science bibliography, https://dblp.org}
}

@inproceedings{crowd1,
  author    = {Adedamola Adepetu and
               Khaja Altaf Ahmed and
               Yousif Al Abd and
               Aaesha Al Zaabi and
               Davor Svetinovic},
  title     = {CrowdREquire: {A} Requirements Engineering Crowdsourcing Platform},
  booktitle = {Wisdom of the Crowd, Papers from the 2012 {AAAI} Spring Symposium,
               Palo Alto, California, USA, March 26-28, 2012},
  series    = {{AAAI} Technical Report},
  volume    = {{SS-12-06}},
  publisher = {{AAAI}},
  year      = {2012}
}

@inproceedings{DBLP:conf/enase/AS26,
  author       = {Vimaleswar A and
                  Arpit Sharma},
  title        = {Towards Interpretable Formal Software Requirements: Empirical Assessment
                  of Open-Source LLMs for {LTL} to {NL} Translation},
  booktitle    = {Proceedings of the 21st International Conference on Evaluation of
                  Novel Approaches to Software Engineering, {ENASE} 2026, Benidorm,
                  Spain, May 22-24, 2026, Volume 1},
  pages        = {76--88},
  publisher    = {{SCITEPRESS}},
  year         = {2026},
  url          = {https://doi.org/10.5220/0014814600004015},
  doi          = {10.5220/0014814600004015},
  bibsource    = {dblp computer science bibliography, https://dblp.org}
}

@article{AtaeiCGWMT25,
  author       = {Mohammadmehdi Ataei and
                  Hyunmin Cheong and
                  Daniele Grandi and
                  Ye Wang and
                  Nigel Morris and
                  Alexander Tessier},
  title        = {Elicitron: {A} Large Language Model Agent-Based Simulation Framework
                  for Design Requirements Elicitation},
  journal      = {J. Comput. Inf. Sci. Eng.},
  volume       = {25},
  number       = {1},
  year         = {2025},
  doi          = {10.1115/1.4067388},
  bibsource    = {dblp computer science bibliography, https://dblp.org}
}

@inproceedings{cosler2023nl2spec,
  author       = {Matthias Cosler and
                  Christopher Hahn and
                  Daniel Mendoza and
                  Frederik Schmitt and
                  Caroline Trippel},
  title        = {nl2spec: Interactively Translating Unstructured Natural Language to
                  Temporal Logics with Large Language Models},
  booktitle    = {{CAV} Proceedings, Part {II}},
  series       = {LNCS},
  volume       = {13965},
  pages        = {383--396},
  year         = {2023},
  url          = {https://doi.org/10.1007/978-3-031-37703-7\_18},
  bibsource    = {dblp computer science bibliography, https://dblp.org}
}
\end{document}